\documentclass[conference]{IEEEtran}
\IEEEoverridecommandlockouts
\usepackage{url}
\usepackage{algorithm}
\usepackage{algpseudocode}
\usepackage{cite}
\usepackage{amsmath,amssymb,amsfonts}
\usepackage{graphicx}
\usepackage{multirow}
\usepackage{textcomp}
\usepackage{xcolor}
\def\BibTeX{{\rm B\kern-.05em{\sc i\kern-.025em b}\kern-.08em
    T\kern-.1667em\lower.7ex\hbox{E}\kern-.125emX}}
\begin{document}

\title{Astraea: Traffic-Aware Topology Reduction for Scalable Routing in LEO Satellite Networks\\
\thanks{This work was supported by the Shanghai Municipal Commission of Economy and Informatization under Project No. 2025-GZL-RGZN-01006.}
}

\author{
\IEEEauthorblockN{
Zhaoqing Jiang$^{1}$, Lin Shang$^{2}$, Jingyi Qian$^{2,3}$,
Jin Zhao$^{1}$, Kun Qiu$^{1}$, Yue Gao$^{1}$
}
\IEEEauthorblockA{
$^{1}$Fudan University, Shanghai, China\\
$^{2}$Shanghai Spacesail Technologies Co., Ltd., Shanghai, China\\
$^{3}$Tongji University, Shanghai, China\\
25113050051@m.fudan.edu.cn, lin.shang@spacesail.net,
jingyi.qian@spacesail.net,\\
jzhao@fudan.edu.cn, qkun@fudan.edu.cn, gao.yue@fudan.edu.cn
}
}


\maketitle

\begin{abstract}
Ultra-dense low Earth orbit (LEO) satellite constellations rely on large-scale routing to provide global connectivity under non-uniform and time-varying traffic demand. A significant technical challenge in such networks is the computation and maintenance of scalable routes over rapidly changing topologies. Traditional full-topology approaches require the control plane to track thousands of moving satellites and inter-satellite links and repeatedly compute paths over the complete physical graph, resulting in substantial computation overhead. Moreover, this overhead becomes increasingly prohibitive as constellation size and traffic dynamics grow. In this paper, we introduce Astraea, a traffic-aware hierarchical routing architecture designed to address this challenge. Astraea identifies demand-critical satellites under traffic and visibility constraints, constructs a sparse logical topology, and maps logical routes onto feasible multi-hop physical paths. Specifically, Astraea reduces a 9,602-satellite physical topology to an average of 3,110 key satellites, achieving a 3.09$\times$ reduction in topology scale. To reduce online route-search overhead, Astraea precomputes the logical topology and stores the physical paths between key satellites offline, while hierarchical routes are computed online over these precomputed structures. Our evaluation results show that Astraea can accelerate Dijkstra-based path computation by 6.12$\times$, demonstrating substantial improvements in routing scalability.
\end{abstract}


\section{Introduction}
With the development of satellite technology, low Earth orbit (LEO) satellite systems are evolving into mega-constellations composed of thousands of satellites. Their low propagation delay, wide coverage, and flexible deployment enable broadband connectivity for remote, mobile, and underserved users worldwide. Starlink is the most prominent example: by the end of 2025, it had served more than 9 million customers and operated over 9,000 active satellites\cite{starlink2025progress}; meanwhile, the FCC has authorized SpaceX to expand its next-generation Starlink system to 15,000 satellites\cite{fcc2026nextgen}. Other LEO systems, including OneWeb\cite{oneweb}, Qianfan\cite{qianfan}, and Kuiper\cite{kuiper}, are also under deployment or planning, accelerating global satellite Internet development.

One of the technical challenges in mega-constellations is scalable routing computation\cite{zhang2022scalable}. At each snapshot, end-to-end paths must be computed over the physical satellite topology. Although orbital motion is predictable and each satellite maintains only a bounded number of ISLs, satellite positions, link availability, and access relationships vary continuously. Non-uniform and time-varying traffic demand also changes satellite and link loads. Upon receiving updated topology and demand states, the control plane must rapidly recompute routes to adapt to these dynamics. The shorter the update and computation time, the faster the network responds to these changes. However, expanding the scale of constellations forces the control plane to maintain and search a massive time-varying graph\cite{sate}.

In full-topology routing, let $G_t=(V_t,E_t)$ denote the physical graph at time snapshot $t$. A Dijkstra query requires $O(|E_t|+|V_t|\log|V_t|)$ computation. For $M$ traffic demands, route computation can therefore incur $O(M(|E_t|+|V_t|\log|V_t|))$ overhead. LEO constellations may contain nearly ten thousand satellites and a comparable number of dynamic ISLs at each snapshot. Moreover, the routing state must be redistributed whenever links appear or disappear. As topology and traffic demand evolve, this process must be repeated, further increasing computation overhead.

Existing studies address LEO routing scalability through constellation reduction~\cite{megareduce,tinyleo,howmanyleo}, hierarchical routing and scalable planning~\cite{short,satflow,eunomia,geocheckpoint,selfdriving}.
Other studies optimize ISL connectivity and dynamic
topologies~\cite{topology27000,topologyparameters,dynastn,dotd}. Unlike these methods, Astraea constructs a compact logical routing graph to reduce the online route-search space.

Astraea is motivated by the observation that traffic distribution shows spatio-temporal unevenness, so that satellites do not contribute equally to traffic delivery. In our preliminary full topology profiling over the generated traffic matrix, the top 20\% most heavily loaded satellites account for 55.6\% of the hop-weighted relay load, whereas the bottom 20\% account for only 1.76\%; satellites covering high-demand grids carry 2.14$\times$ the relay load of those covering low-demand regions. Astraea therefore extracts demand-critical satellites, builds a sparse logical graph over them, and expands logical routes into feasible multi-hop physical paths. In a 9,602-satellite setting, Astraea selects an average of 3,110 key satellites, achieving a 3.09$\times$ topology reduction and speeding up Dijkstra-based path computation by 6.12$\times$.

The main contributions are as follows:

\begin{itemize}
\item We propose Astraea, a traffic-aware hierarchical routing framework that  reduces online route-search overhead in large-scale constellations.

\item We develop demand-driven key-satellite selection and sparse logical-topology construction, with precomputed physical-path realizations and local fallback mechanisms.

\item We evaluate Astraea across four LEO constellations, demonstrating substantial route-computation speedups with limited degradation in routing success and path quality.
\end{itemize}

\section{Background}
\subsection{LEO Satellite Networks}

\begin{figure}[!t]
\centering
\includegraphics[width=0.9\linewidth]{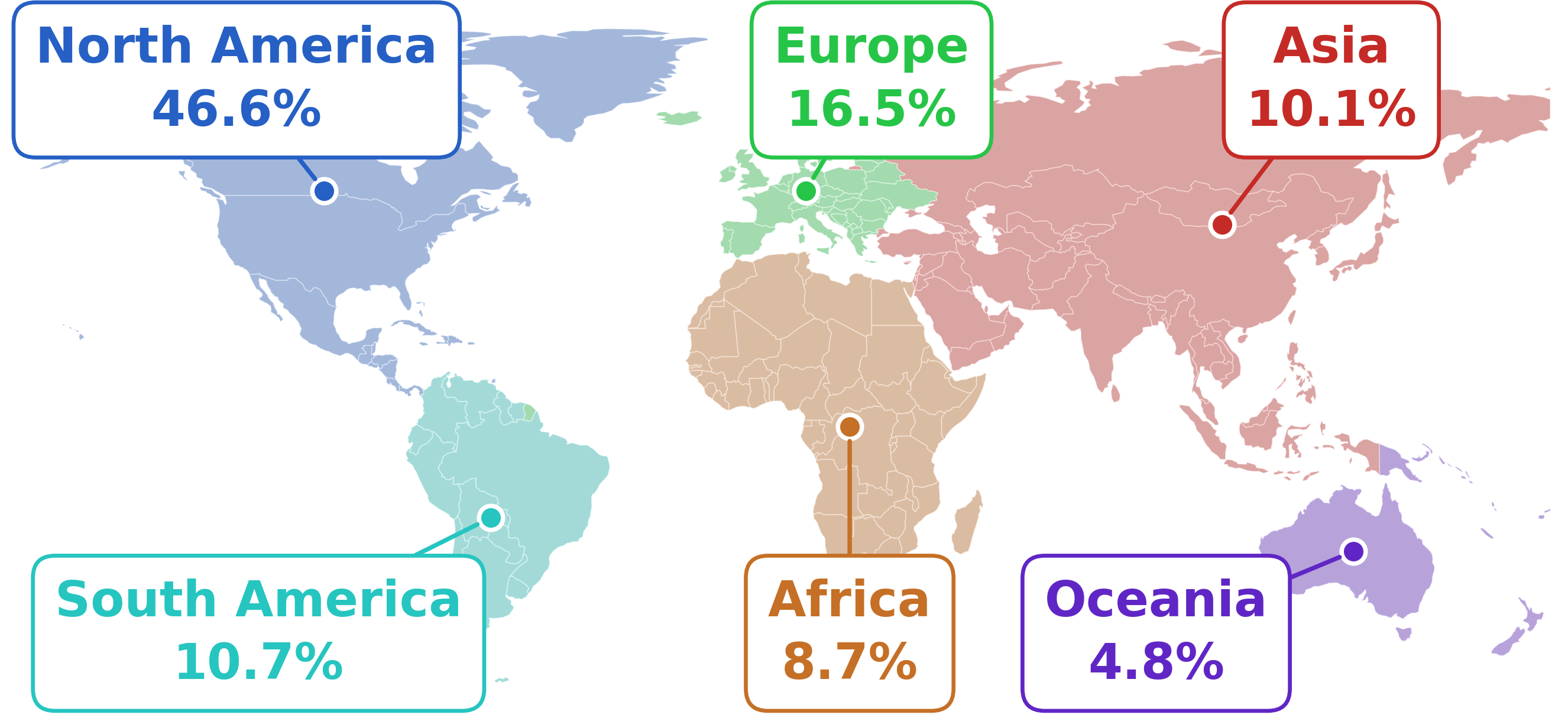}
\vspace{1mm}

{\footnotesize (a) Spatial heterogeneity of global traffic demand.}
\vspace{2mm}

\includegraphics[width=0.9\linewidth]{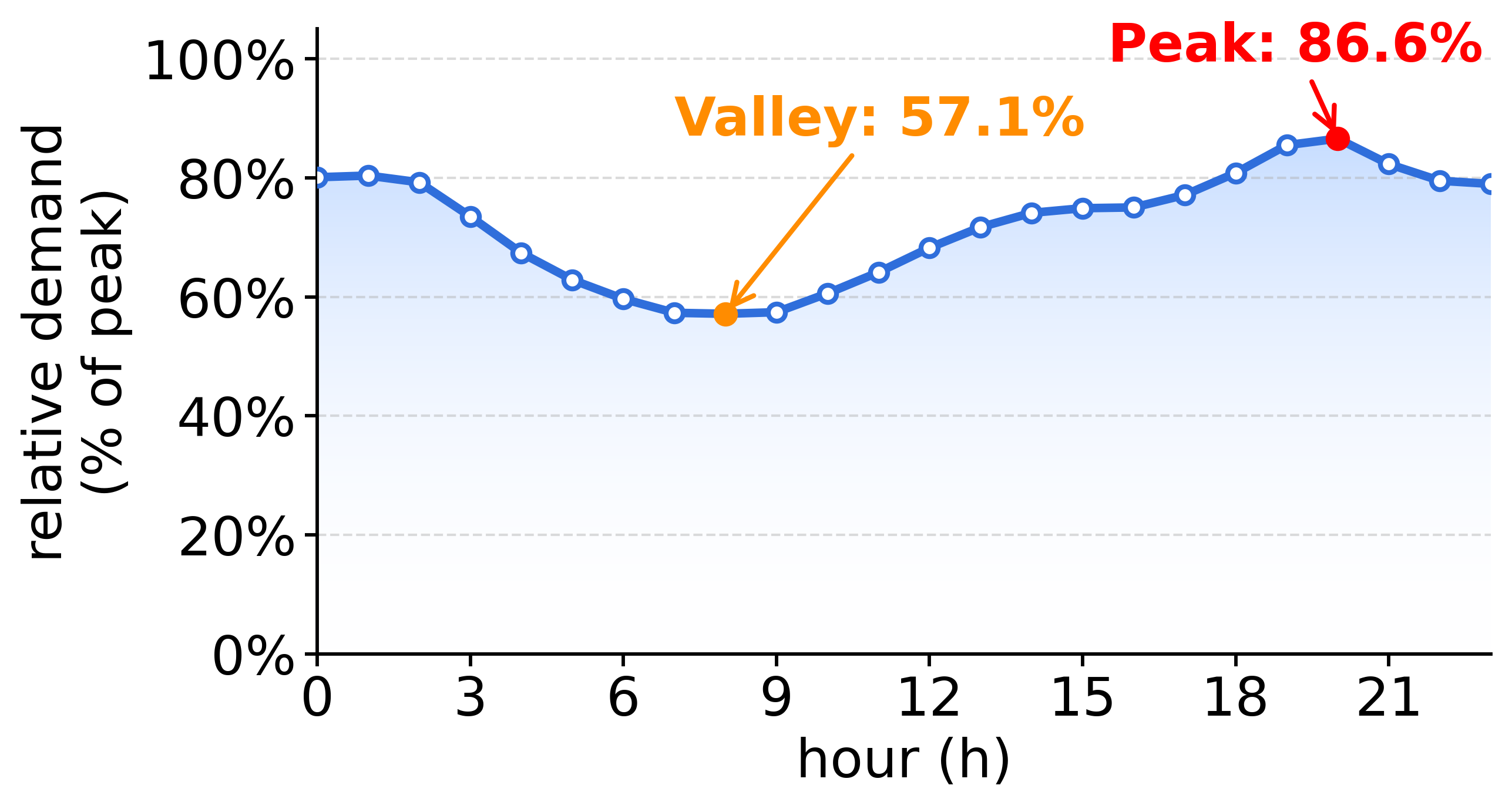}
\vspace{1mm}

{\footnotesize (b) Temporal dynamics of traffic demand within a day.}
\caption{Spatio-temporal heterogeneity of Starlink traffic demand. 
The traffic statistics are derived from Cloudflare Radar observations for AS14593 (SPACEX-STARLINK)\cite{cloudflare_as14593}.}
\label{fig:traffic_demand}
\end{figure}

The scenario studied in this paper is a LEO satellite constellation composed of thousands of moving satellites. Satellites are distributed across multiple orbital planes and establish user links and ISLs for access and relay transmission. LEO satellites move rapidly, so their coverage areas and feasible ISLs change over time. We divide the terrestrial service area into geographic grids $\mathcal{R}=\{r_1,r_2,\ldots,r_M\}$.
Because population and network usage are unevenly distributed, traffic demand differs among grids and varies throughout the day. This produces an imbalance in satellite routing importance: satellites serving high-demand regions carry more access and relay traffic, whereas many others contribute little at a given snapshot. Fig.~\ref{fig:traffic_demand} shows this spatio-temporal traffic heterogeneity.

\subsection{Routing Topology}
A routing topology represents the connectivity used to compute end-to-end paths. At snapshot $t$, the physical LEO network is modeled as an undirected graph $G_t=(V_t,E_t)$, where $V_t$ contains all currently available satellites and $E_t$ contains feasible ISLs. A physical ISL exists only when its endpoints satisfy visibility, communication-range, and line-of-sight constraints. In full-topology routing, the control plane maintains this complete time-varying graph and computes every route for each demand directly over it, while any satellite in $V_t$ may serve as an intermediate forwarding node.

A logical topology is a compact graph $G'_t = (V'_t,E'_t)$, where $V'_t\subseteq V_t$ is a subset of satellites. A logical edge maps to a multi-hop path $P_t(u,v)=\langle u=s_0,s_1,\ldots,s_m=v\rangle$ in $G_t$. Constructing this topology must jointly consider demand relevance and physical realizability. This relationship between the two topologies forms the basis of Astraea.

\subsection{Time Snapshot}

We model the time-varying LEO network as a sequence of discrete snapshots $\mathcal{G}=\{G_1,G_2,\ldots,G_T\}$, where each $G_t$ represents the physical topology constructed from satellite positions and feasible ISLs at time $t$. In our evaluation, we use six representative snapshots over a 24-hour traffic trace. At each snapshot, Astraea independently reconstructs the physical topology, determines satellite-to-grid visibility, selects key satellites, and constructs the logical routing graph. Routes are evaluated using the corresponding topology and traffic state. Cross-snapshot topology reuse and continuous update scheduling are beyond the scope of this study.

\begin{figure*}[htbp]
\centerline{\includegraphics[width=1\linewidth]{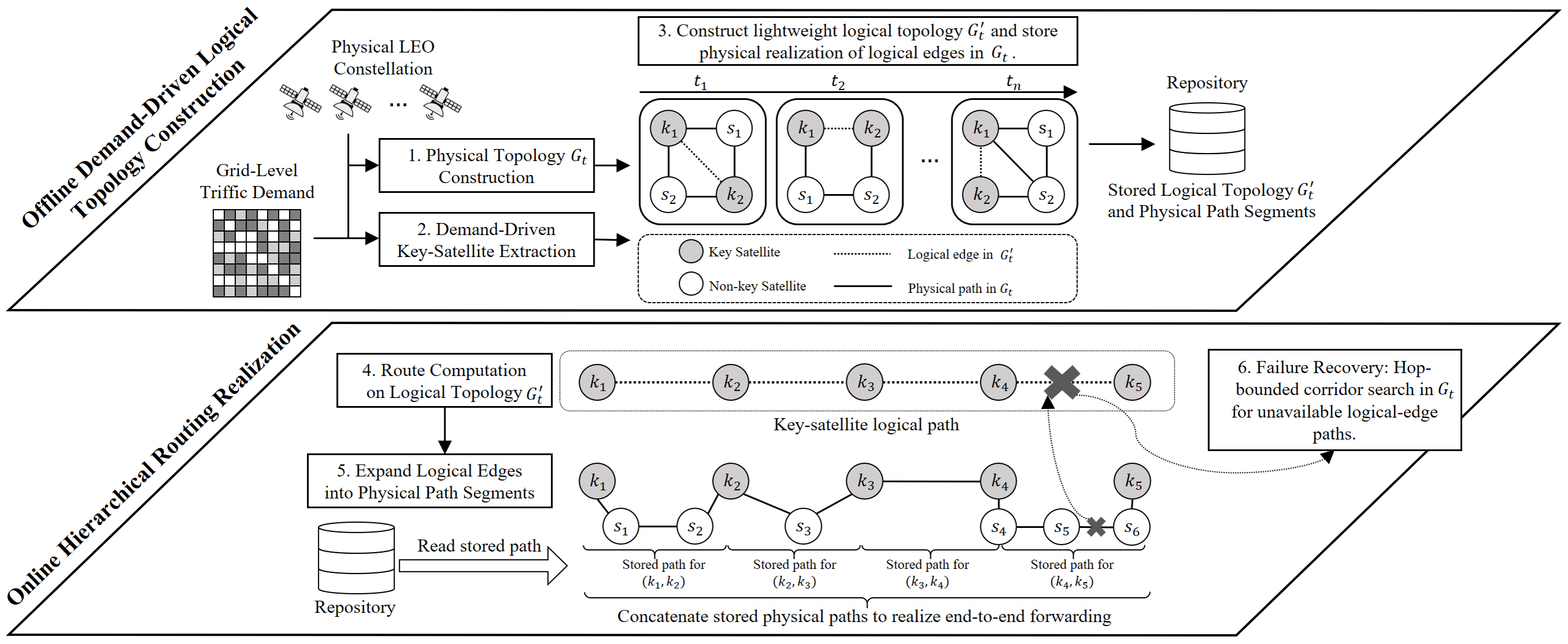}}
\caption{Overview of Astraea.}
\label{fig:overview}
\end{figure*}

\section{Design Overview}
We propose Astraea, a lightweight routing framework for mega-constellations that reduces route-computation overhead. Given the traffic demand and physical constellation, Astraea first extracts demand-critical key satellites, constructs a sparse logical topology, and precomputes the corresponding physical paths between key satellites offline. During online routing, it computes a logical route over the lightweight topology and realizes the end-to-end forwarding path by expanding each logical edge into its stored physical path. In this way, Astraea reduces the routing search space while preserving feasible forwarding over the original physical constellation. Fig.~\ref{fig:overview} illustrates the overall workflow of Astraea.

\subsection{Demand-driven Key-satellite Extraction}
\textbf{Basic sparsification setup:} We divide the Earth into geographic grids $\mathcal{R}$ and derive grid-level user density from population data~\cite{gpwv4}. Let $u_r$ denote the population density of grid $r\in\mathcal{R}$, and $\gamma_{pop}$ be a smoothing factor to enhance user representation in sparsely populated areas. The normalized demand probability of grid $r$ is \eqref{eq:grid_demand_probability}. To translate demand into satellite service requirements, we calculate the required number of serving satellites for each grid as \eqref{eq:sat_num}. $U_{\mathrm{tot}}$ is the total number of users and $C_{\mathrm{sat}}$ is the per-satellite user capacity. The resulting demand vector $\mathbf{K}=\{k_r\}$
specifies the service requirements of all grids.
\begin{equation}
p_r = \frac{u_r + \gamma_{pop}}{\sum_{h \in \mathcal{R}} (u_h+\gamma_{pop})},
\label{eq:grid_demand_probability}
\end{equation}
\begin{equation}
k_r = \left\lceil \frac{U_{tot} p_r}{C_{\mathrm{sat}}} \right\rceil.
\label{eq:sat_num}
\end{equation}

\textbf{Visible candidate set:}
At each snapshot, we identify the visible satellite set $\mathcal{V}_r$ for each grid $r$ under minimum-elevation and maximum-slant-range constraints. To preserve traffic-important satellites, we route the generated traffic matrix over the full physical topology and accumulate the traffic load carried by each satellite. The resulting score $\phi_s$
represents the routing importance of satellite $s$, with larger values indicating greater contributions to traffic delivery.


\textbf{Key-satellite selection:}
Grids are processed in descending order of $k_r$. For each grid $r$, we select visible satellites with remaining assignment capacity according to the marginal gain $\Delta_{r,s}=\phi_s-\lambda(1-x_s)$, 
where $x_s\in\{0,1\}$ indicates whether satellite $s$ is already selected. A larger $\lambda$ encourages satellite reuse and reduces the
number of key satellites.

After each assignment, the remaining capacity is updated. The process continues until the grid demand is satisfied or no feasible candidate remains. Each satellite can be associated with at most $C$ grids, and any unmet demand is recorded. 

\subsection{Logical Topology Construction}
We construct a sparse logical graph $G'_t=(V'_t,E'_t)$ over the key
 satellites $V'_t$. 
To avoid examining all $O(|V'_t|^2)$ node pairs, each key satellite selects up to $Q$ physically nearby key satellites within $H_{\mathrm{abs}}$ hops and up to $Q$ additional satellites with high traffic affinity. Their union forms the candidate-neighbor set. Let $A_g\subseteq V'_t$ denote the key-satellite set assigned to grid $g$. The traffic affinity between two key satellites $u$ and $v$ is defined as
\begin{equation}
D_{uv}
=
\sum_{g:u\in A_g}
\sum_{h:v\in A_h}
\frac{t_{gh}+t_{hg}}{|A_g||A_h|},
\end{equation}
where $t_{gh}$ denotes the traffic from grid $g$ to grid $h$. A larger $D_{uv}$
indicates stronger traffic affinity.

For each candidate pair $(u,v)$, Astraea searches for a minimum-delay physical path $P^0_{uv}$ subject to the hop constraint $H(P^0_{uv})\leq H_{\mathrm{abs}}$. Candidates without feasible physical realizations are discarded. The physical path and its delay and hop count are stored
for subsequent logical-edge construction.

Each realizable candidate edge is scored according to traffic affinity,
endpoint importance, and physical realization quality:
\begin{equation}
S_{uv}
=
\lambda_1\widetilde{D}_{uv}
+
\lambda_2\widetilde{I}_{uv}
+
\lambda_3\widetilde{Q}_{uv},
\end{equation}
where $I_{uv}=(\phi_u+\phi_v)/2$, $Q_{uv}=1/H(P_{uv}^{0})$, and the
tilde denotes max normalization over all realizable candidates. Each key
satellite initially retains its top-$K$ highest-scoring neighbors.

To mitigate delay inflation and preserve connectivity, Astraea augments the initial logical graph.  For a realizable candidate edge $(u,v)$, let $L_{uv}=D(P_{uv}^{0})$ denote its stored physical
delay. The edge is added when $d_{G'}(u,v)>\tau L_{uv}$ or when $u$ and $v$ are disconnected. The augmentation is subject to the soft degree bound $\Delta_{\max}^{\mathrm{span}}$, which may be exceeded only when necessary to connect disconnected nodes or components. The resulting logical graph reduces the routing search space while limiting delay stretch among the examined candidate pairs.

\subsection{Hierarchical Route Realization}
Routing is performed in two stages. In the first stage, a coarse-grained route is computed on the key-satellite logical graph $P'_f = (k_0,k_1,\ldots,k_m)$, where $k_0$ and $k_m$ are the source and destination key satellites. 

In the second stage, every logical edge $(k_i,k_{i+1})$ is expanded into its stored physical realization $P_{k_i k_{i+1}}$. Before expansion, the system verifies that all physical links remain available. If the stored path remains feasible, its physical path is directly reused.

When the stored path is missing or invalid, we perform a local corridor search. Let $h_u(x)$ and $h_v(x)$ denote the physical-hop distances from $u$ and $v$ to node $x$. The corridor is defined as
\begin{equation}
V_{uv}^{\mathrm{cor}}
=
\left\{
x\in V:
h_u(x)+h_v(x)\le H_{abs}
\right\},
\end{equation}

Within this corridor, the fallback path minimizes
\begin{equation}
C(P_{uv})=
\sum_{(i,j)\in P_{uv}}
\left(
\alpha d_{ij}
+\beta \ell_{ij}
+\gamma \xi_{ij}
+\delta r_{ij}
\right),
\end{equation}
where $\ell_{ij}$ is the normalized link load, $\xi_{ij}$ is link
instability, and $r_{ij}$ penalizes intermediate non-key relay nodes.
The search is subject to the hop, delay, residual-bandwidth, and relay-policy
constraints.

Finally, the end-to-end physical path is obtained by concatenating the
physical realizations of all logical segments:
\begin{equation}
P_f^{\mathrm{phy}}
=
P_{k_0k_1}\oplus P_{k_1k_2}\oplus\cdots\oplus P_{k_{m-1}k_m}.
\end{equation}
Repeated logical-edge realizations are cached to avoid redundant validation
and fallback searches. Logical-graph construction and physical-path
precomputation are performed offline for each snapshot, whereas online
routing time includes logical route computation, stored-path validation,
physical-path expansion, and any necessary corridor fallback search.

\section{Evaluation}
\textbf{Experimental setup:} We evaluate four constellation configurations—Telesat, Qianfan, Starlink-4,236, and Starlink-9,602—as summarized in Table~\ref{tab:constellation_parameters}. Among them, only the Starlink-9,602 constellation is reconstructed and propagated using the TLE records\cite{celestrak}; the other three constellations are modeled using the predefined orbital parameters listed in Table~\ref{tab:constellation_parameters}. The implementation uses Python 3.13.5, NumPy 2.1.3, NetworkX 3.4.2, and Matplotlib 3.10.0. All experiments are conducted on a Windows 11 workstation equipped with a 16-logical-core Intel x86-64 CPU and 32 GB of RAM. The default experimental parameters are summarized in Table~\ref{tab:parameters}.

\begin{table}[htbp]
\centering
\caption{Constellation parameters used in the experiments}
\label{tab:constellation_parameters}
\scriptsize
\setlength{\tabcolsep}{4pt}
\renewcommand{\arraystretch}{1.15}
\begin{tabular}{|c|c|c|c|c|c|}
\hline
\textbf{Constellation}
 & \textbf{Orbital}
 & \textbf{Num.}
 & \textbf{Num.}
 & \textbf{Altitude}
 & \textbf{Inclination} \\
 & \textbf{shell}
 & \textbf{satellites}
 & \textbf{orbits}
 & \textbf{$H$ (km)}
 & \textbf{angle $i$} \\
\hline

\multirow{2}{*}{\textbf{Telesat}}
 & 1 & 78  & 6  & 1015 & $98.98^{\circ}$ \\
 & 2 & 220 & 20 & 1325 & $50.88^{\circ}$ \\
\hline

\textbf{Qianfan}
 & 1 & 2160 & 30 & 650 & $50.0^{\circ}$ \\
\hline

\multirow{4}{*}{\textbf{Starlink-4,236}}
 & 1 & 1584 & 72 & 550 & $53.0^{\circ}$ \\
 & 2 & 1584 & 72 & 540 & $53.2^{\circ}$ \\
 & 3 & 720  & 36 & 570 & $70.0^{\circ}$ \\
 & 4 & 348  & 6  & 560 & $97.6^{\circ}$ \\
\hline

\multirow{4}{*}{\textbf{Starlink-9,602}}
 & 1 & 3292 & 86 & 490.2 & $43.0^{\circ}$ \\
 & 2 & 4460 & 41 & 477.8 & $53.2^{\circ}$ \\
 & 3 & 709  & 50 & 579.2 & $70.0^{\circ}$ \\
 & 4 & 1141 & 40 & 472.7 & $97.3^{\circ}$ \\
\hline

\end{tabular}
\end{table}

\begin{table}[htbp]
\centering
\caption{Default experimental parameters.}
\label{tab:parameters}
\scriptsize
\setlength{\tabcolsep}{4pt}
\renewcommand{\arraystretch}{1.12}
\begin{tabular}{|c|c|}
\hline
\textbf{Parameter} & \textbf{Default value}\\
\hline
$\lambda$ & 0.05\\
\hline
$C$ & 2\\
\hline
$(\lambda_1,\lambda_2,\lambda_3)$ & $(0.3,0.2,0.5)$\\
\hline
$K$ & 4\\
\hline
$Q$ & 40\\
\hline
$\Delta_{\max}^{\mathrm{span}}$ & 12\\
\hline
$H_{\rm abs}$ & 8\\
\hline
$\tau$ & 1.20\\
\hline
$(\alpha,\beta,\gamma)$ & $(0.3,0.2,0.5)$\\
\hline
$\delta$ & 0.1\\
\hline
\end{tabular}
\end{table}

\begin{figure}[htbp]
\centerline{\includegraphics[width=0.9\linewidth]{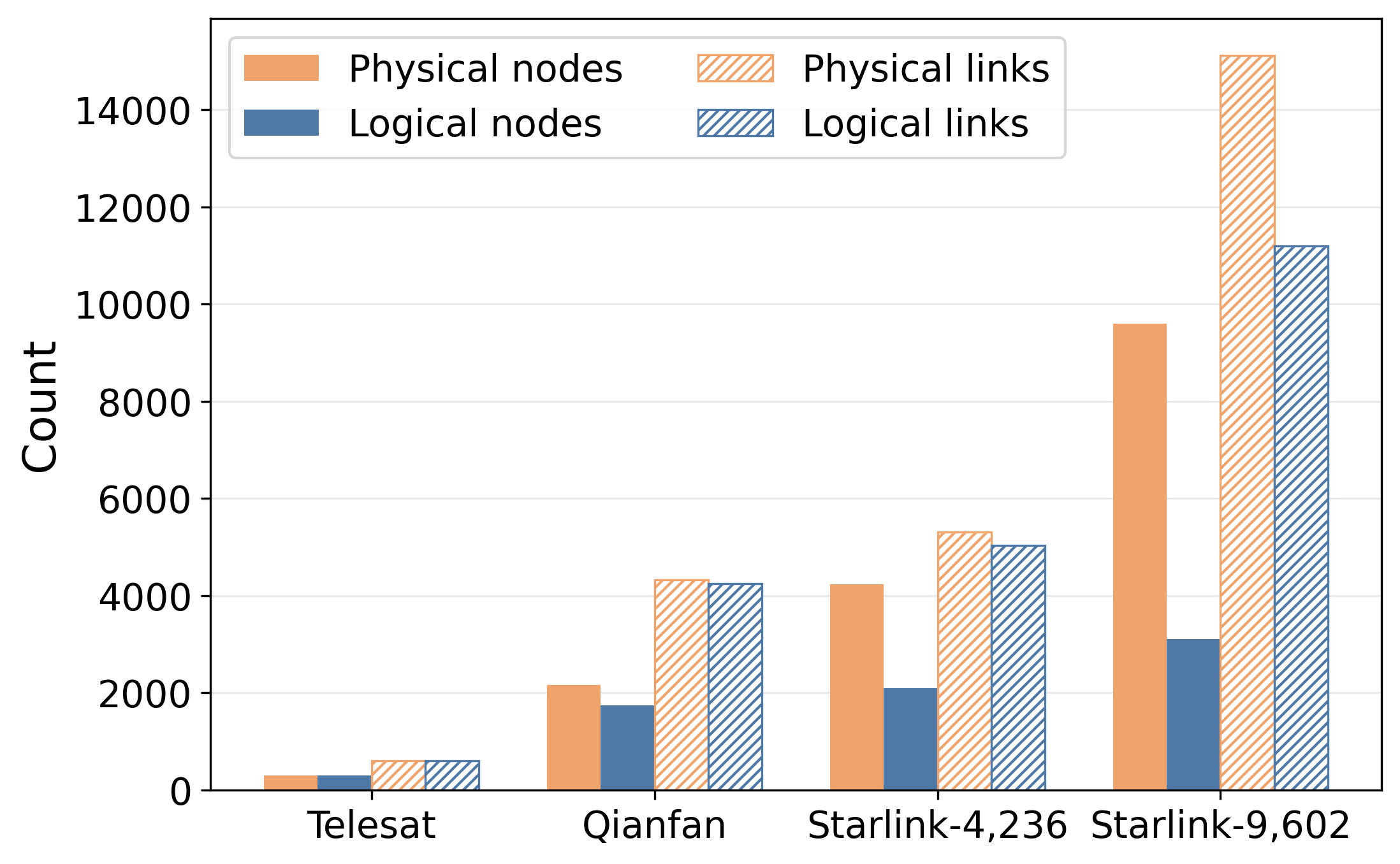}}
\caption{Topology scale reduction.}
\label{fig:topology_compass}
\end{figure}

\begin{figure*}[htbp]
\centerline{\includegraphics[width=0.8\linewidth]{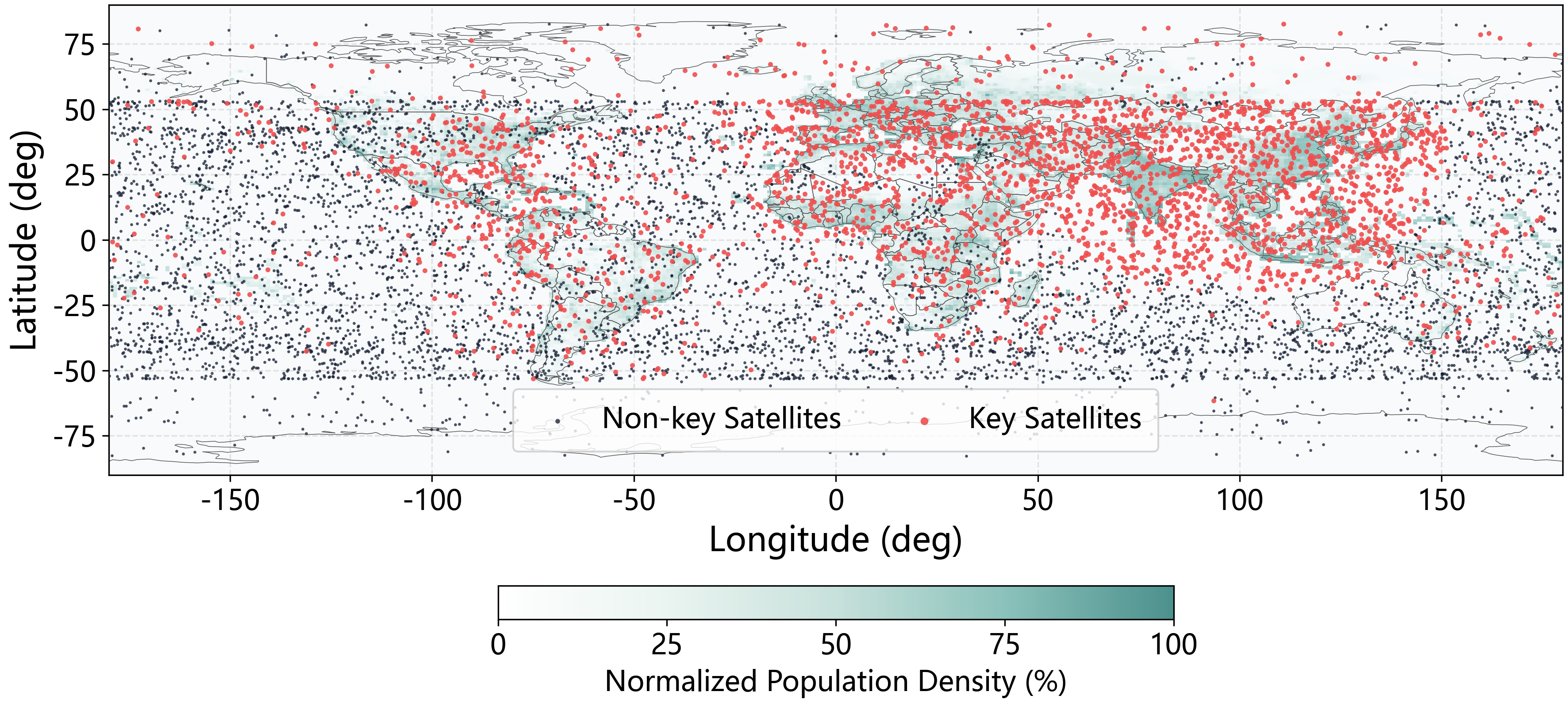}}
\caption{Spatial distribution of selected key satellites under demand-driven LEO network sparsification.}
\label{fig:key_satellite_distribution}
\end{figure*}

\begin{figure*}[htbp]
    \centering
    \begin{minipage}{0.32\textwidth}
        \centering
        \includegraphics[width=\linewidth]{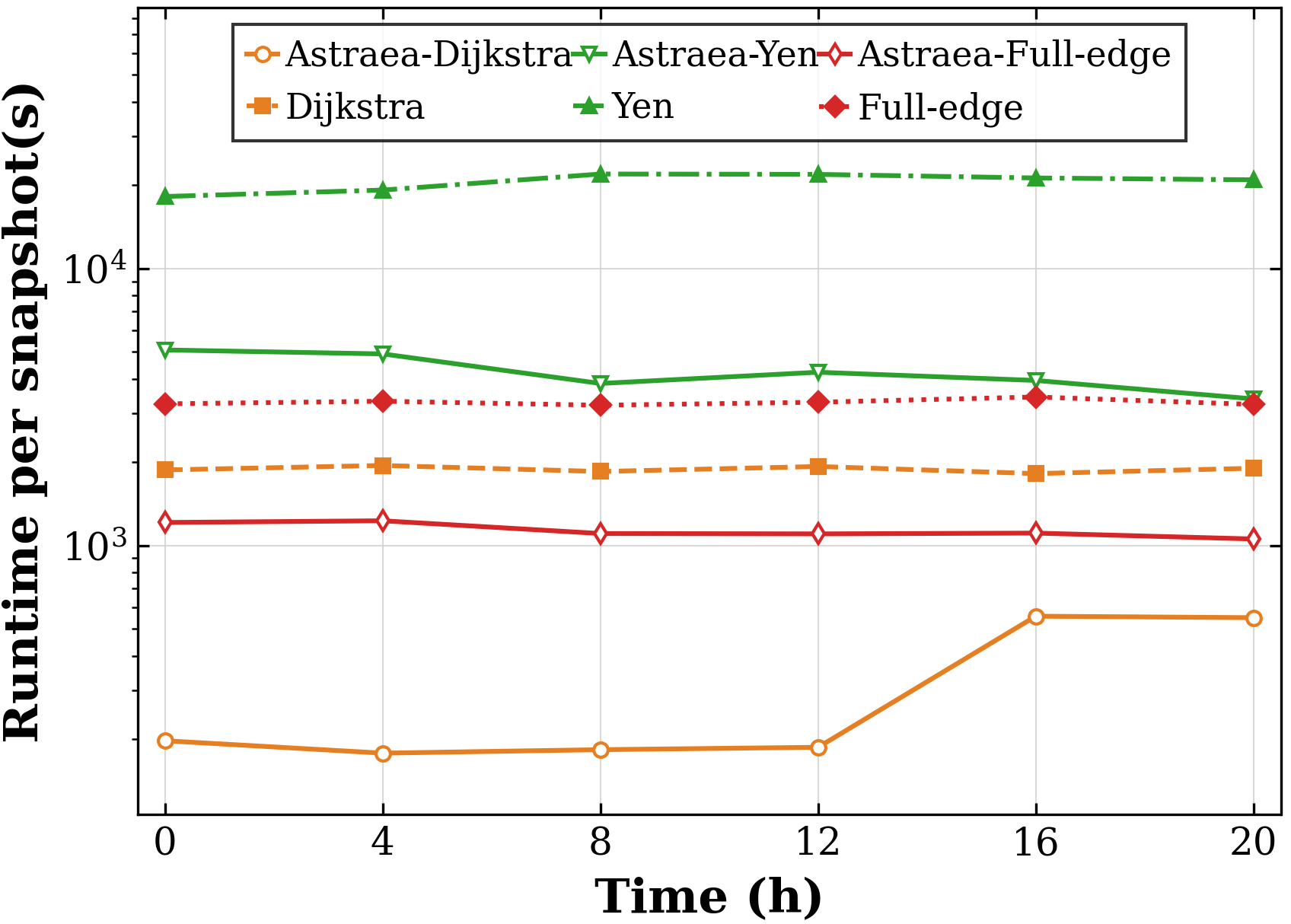}
        \centerline{\footnotesize (a) Runtime across snapshots.}
    \end{minipage}
    \hfill
    \begin{minipage}{0.32\textwidth}
        \centering
        \includegraphics[width=\linewidth]{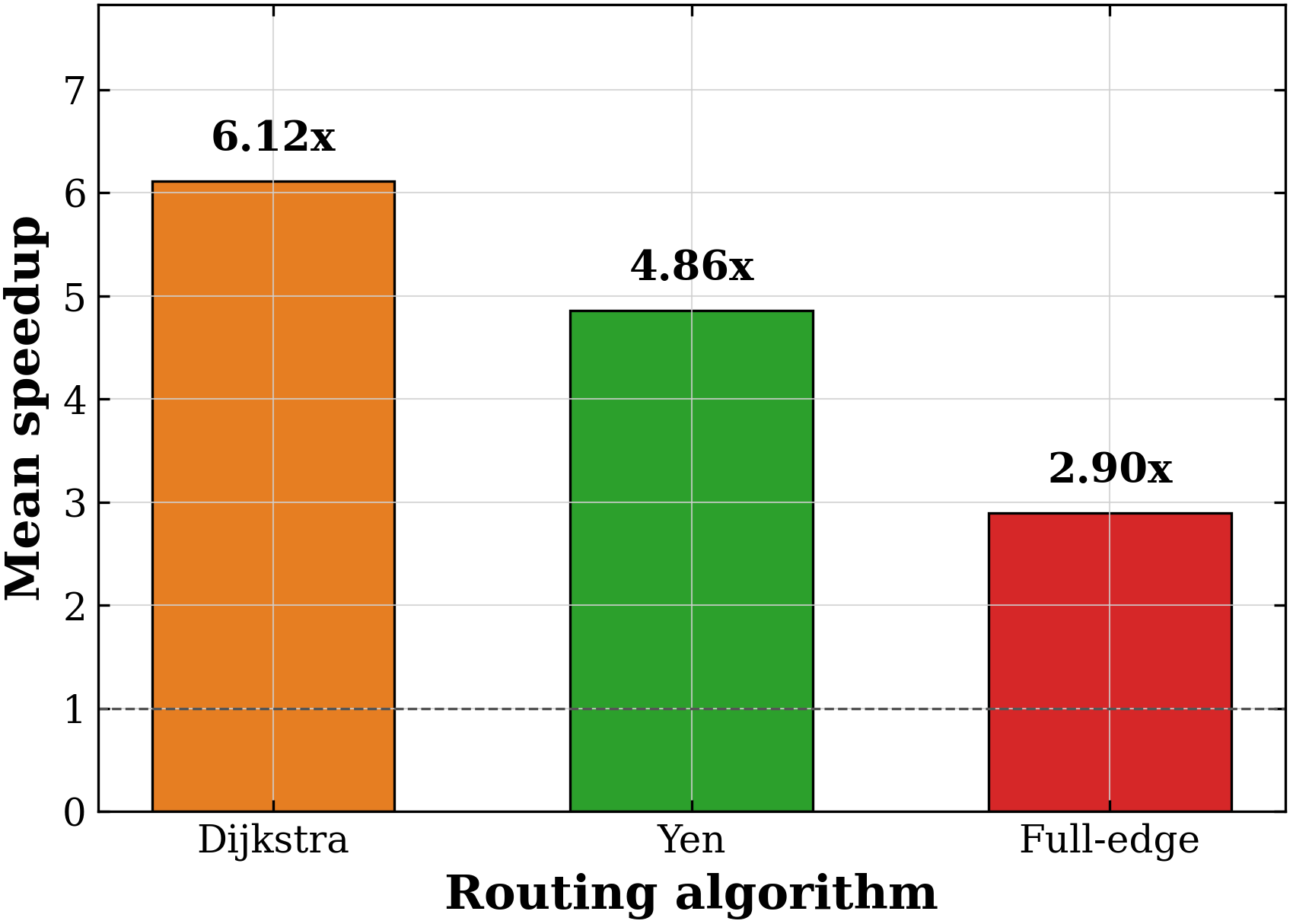}
        \centerline{\footnotesize (b) Astraea speedup.}
    \end{minipage}
    \hfill
    \begin{minipage}{0.32\textwidth}
        \centering
        \includegraphics[width=\linewidth]{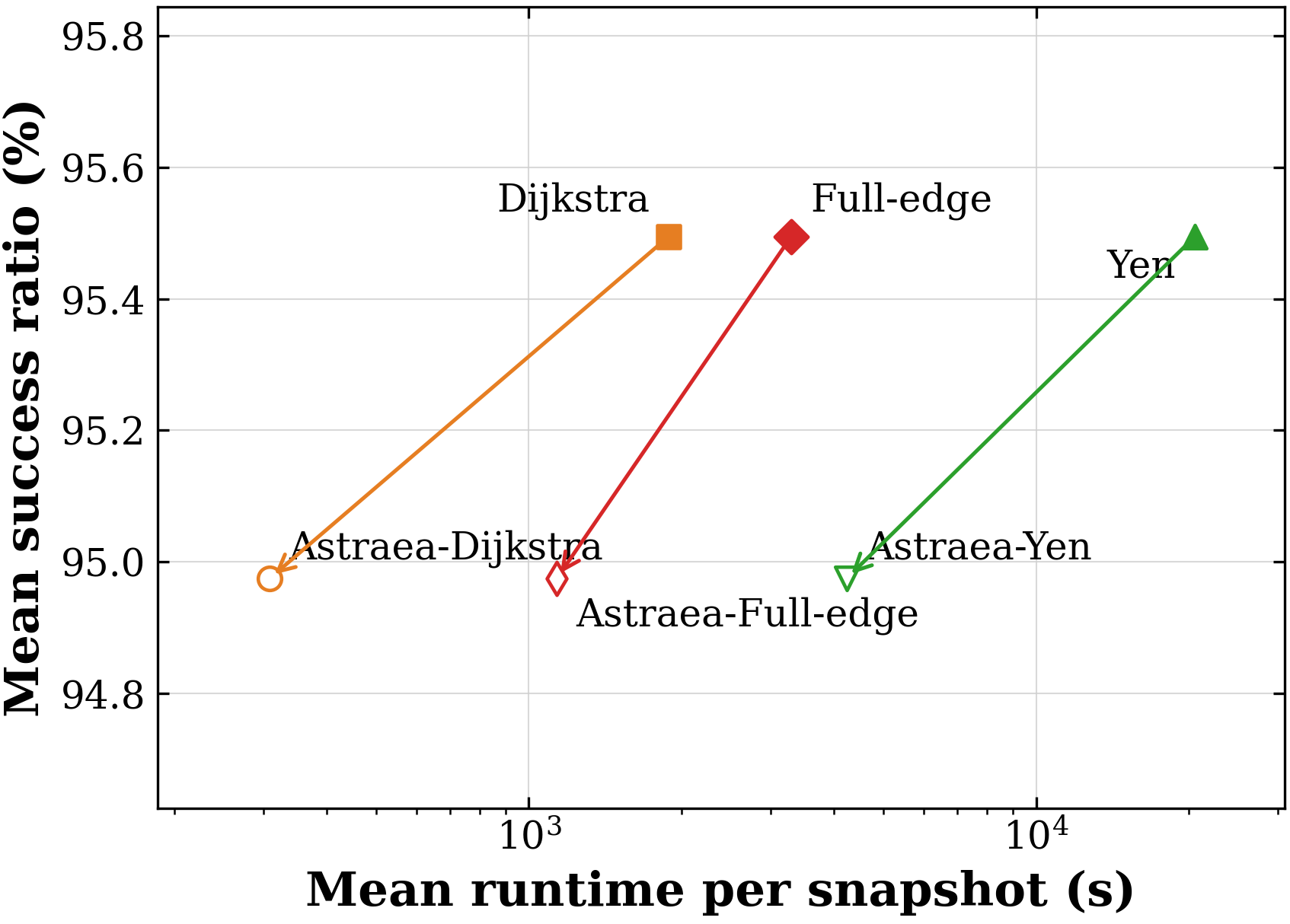}
        \centerline{\footnotesize (c) Quality-efficiency tradeoff.}
    \end{minipage}

    \caption{Routing performance of Astraea.}
    \label{fig:tradeoff}
\end{figure*}

\begin{figure*}[htbp]
\centering
\begin{minipage}{0.32\textwidth}
    \centering
    \includegraphics[width=\linewidth]{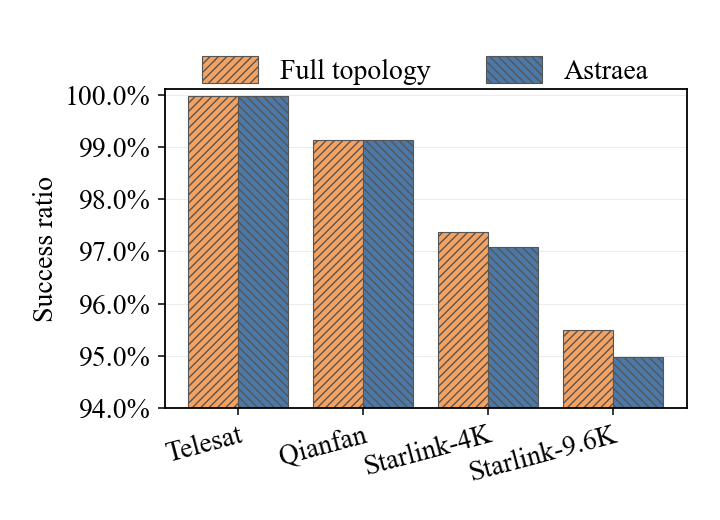}
    \centerline{\footnotesize (a) Routing success ratio.}
\end{minipage}
\hfill
\begin{minipage}{0.32\textwidth}
    \centering
    \includegraphics[width=\linewidth]{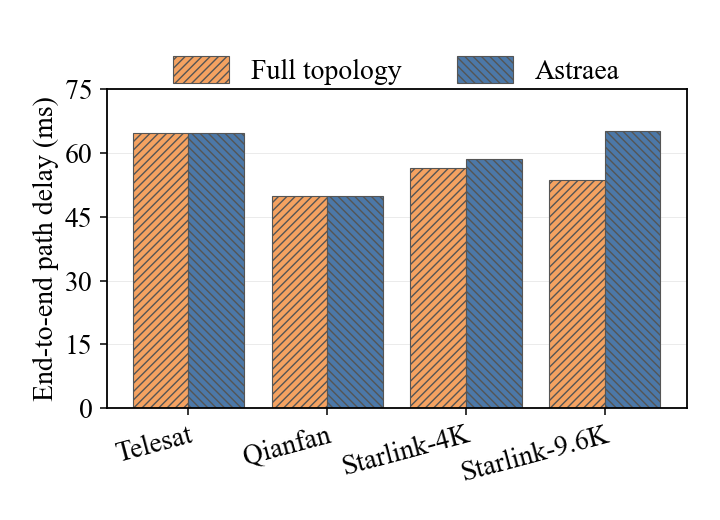}
    \centerline{\footnotesize (b) End-to-end path-delay.}
\end{minipage}
\hfill
\begin{minipage}{0.32\textwidth}
    \centering
    \includegraphics[width=\linewidth]{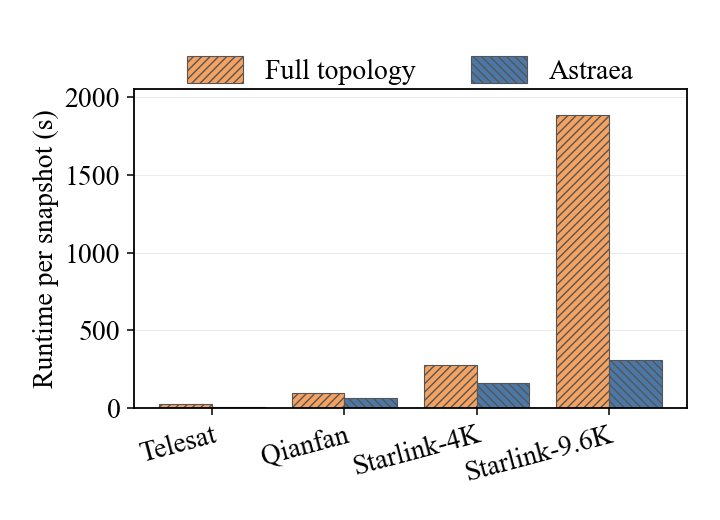}
    \centerline{\footnotesize (c) Route computation time.}
\end{minipage}
\caption{Routing performance under different Constellation.}
\label{fig:routing_comparsion}
\end{figure*}

\textbf{Traffic demand generation:} Traffic flows are generated for grid-to-grid, following a Poisson arrival process with a total traffic
intensity of $\Lambda$. The traffic intensity between grids $\alpha$ and $\beta$ is $\Lambda\eta_t p_\alpha p_\beta$, aligned with user distribution in \eqref{eq:grid_demand_probability}. And $\eta_t$ is the timely traffic factor capturing diurnal variation.

\textbf{Sparsification effectiveness:} For each constellation, every satellite can maintain up to four ISLs, each with a capacity of 200~Gbps, together with one user access link with a capacity of 96~Gbps. Given a required downlink rate of 100~Mbps per user terminal, each satellite can concurrently serve up to 960 users. We divide the terrestrial service area into 4,050 geographic cells and apply the same grid-level service requirements to all constellation configurations.

As shown in Fig.~\ref{fig:key_satellite_distribution}, the selected key satellites are primarily concentrated over densely populated mid-latitude regions, while fewer are retained over oceans and sparsely populated areas, reflecting the demand-driven nature of Astraea. Fig.~\ref{fig:topology_compass} compares the numbers of physical and logical nodes and links for the four constellations. The sparsification benefit becomes more pronounced as the constellation size increases, demonstrating the scalability of the proposed demand-driven approach. For the largest Starlink-9,602 constellation, Astraea reduces the topology from 9,602 physical satellites to 3,110 key satellites, corresponding to a 67.6\% reduction in the number of nodes. Meanwhile, the number of links is also substantially reduced, further lowering the routing-computation overhead.

\textbf{Routing effectiveness:}
Fig.~\ref{fig:tradeoff} evaluates the routing success and computation efficiency of Astraea across six representative snapshots. Compared with routing over the original topology, Astraea maintains closely matched traffic success ratios, with an average decrease of only 0.52 percentage points. Meanwhile, the reduced logical search space substantially accelerates all three routing algorithms, achieving average speedups of 6.12$\times$, 4.86$\times$, and 2.90$\times$ for Dijkstra, Yen, and Full-edge, respectively. The quality--efficiency comparison further shows that Astraea consistently shifts each algorithm toward markedly lower runtime while introducing only a minor reduction in routing success. These results demonstrate that Astraea provides a favorable tradeoff between route-computation efficiency and traffic delivery performance.

Fig.~\ref{fig:routing_comparsion} compares Astraea and full-topology routing, both using Dijkstra. Astraea maintains comparable routing success ratios while introducing additional path delay, particularly in the largest constellation. Meanwhile, it consistently reduces online route-computation time. These results demonstrate that Astraea improves routing scalability through a smaller search space, achieving a favorable tradeoff between computation efficiency and routing performance.

\begin{figure}[htbp]
\centering
\begin{minipage}{0.24\textwidth}
    \centering
    \includegraphics[width=\linewidth]{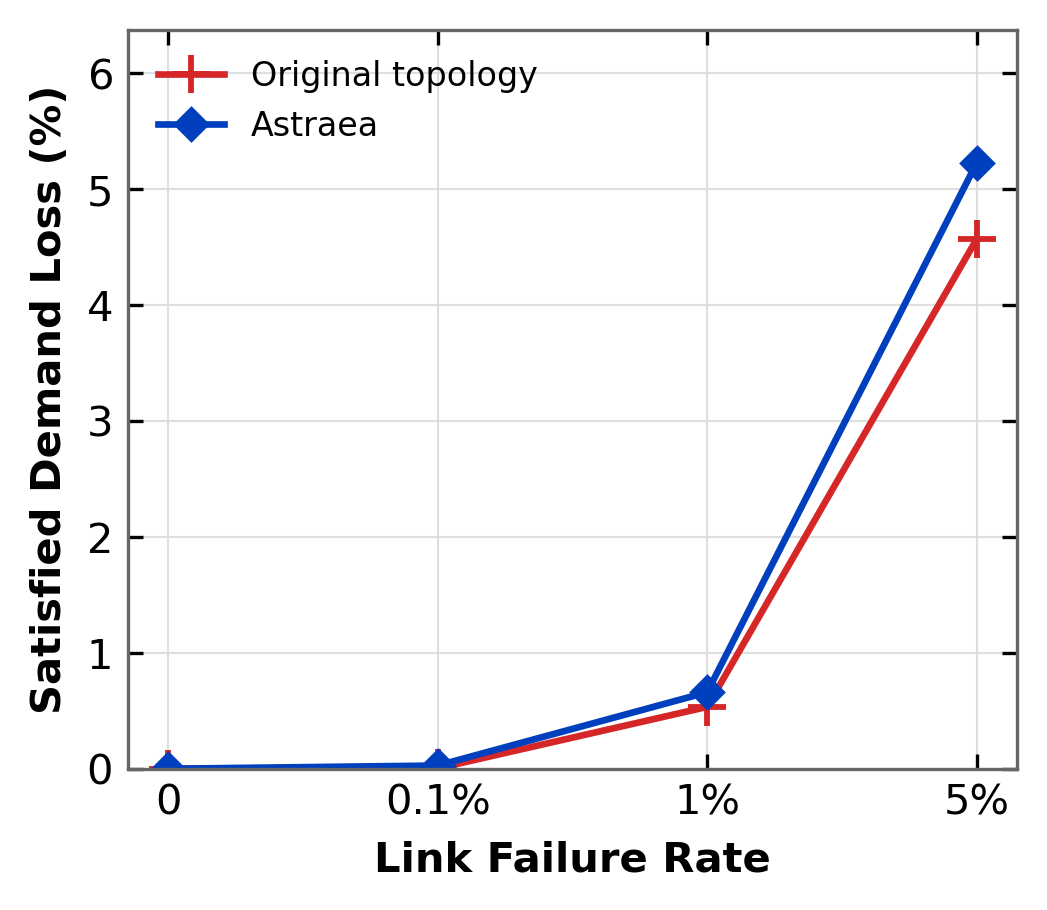}
    \centerline{\footnotesize (a) Random ISL failures.}
    \label{fig:failure_a}
\end{minipage}
\hfill
\begin{minipage}{0.24\textwidth}
    \centering
    \includegraphics[width=\linewidth]{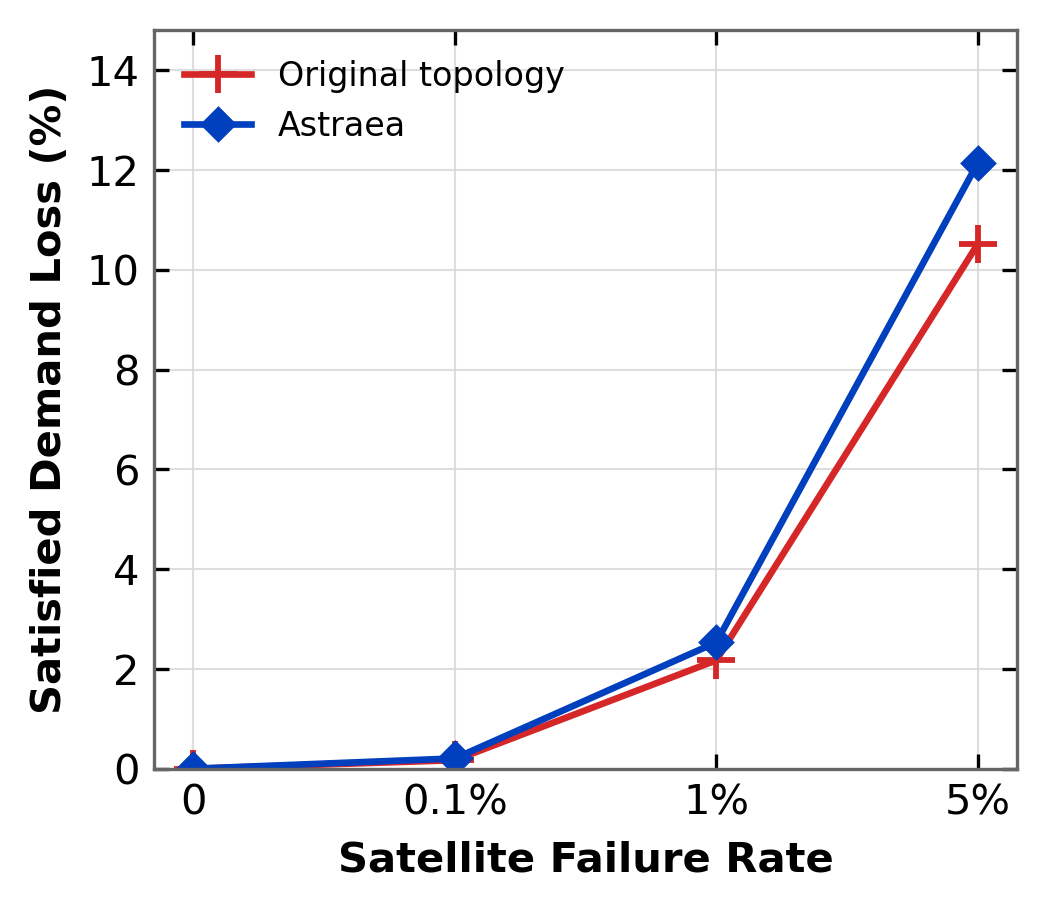}
    \centerline{\footnotesize (b) Random key-satellite failures.}
    \label{fig:failure_b}
\end{minipage}
\caption{Impact of failures.}
\label{fig:impact_of_failures}
\end{figure}

\noindent\textbf{Robustness under unpredictable failures:}
Fig.~\ref{fig:impact_of_failures} evaluates the robustness of Astraea under random ISL and key-satellite failures. As shown in Fig.7(a), both Astraea and original-topology routing exhibit negligible demand loss at a 0.1\% ISL failure rate. Even at a 5\% failure rate, representing a rare and severe failure scenario, Astraea incurs only 5.2\% demand loss, compared with 4.6\% for original-topology routing. As shown in Fig.7(b), key-satellite failures cause greater degradation because they affect both access assignments and routing paths. At a 5\% satellite failure rate, Astraea experiences 12.2\% demand loss, compared with 10.6\% for original-topology routing. These results demonstrate that Astraea maintains routing performance close to that of the full topology, even under severe failures, by reusing unaffected physical paths and locally repairing disrupted logical segments.

\section{Conclusion}

This paper presented Astraea, a demand-driven logical-topology framework for scalable routing in ultra-dense LEO satellite networks. Astraea selects demand-critical key satellites to construct a lightweight topology. Logical routes computed over this topology are then mapped to feasible multi-hop paths in the physical network.

Evaluations across four constellation configurations show that Astraea reduces the largest 9,602-satellite topology to 3,110 key satellites, achieving a 3.09$\times$ reduction. Astraea achieves average speedups of 6.12$\times$, 4.86$\times$, and 2.90$\times$ for Dijkstra, Yen, and Full-edge routing, respectively. It also remains robust under ISL and key-satellite failures through physical-path remapping. These results demonstrate that Astraea improves routing scalability without significantly compromising performance or robustness. Future work will investigate adaptive key-satellite selection and multi-slot route realization under rapidly changing traffic and network conditions.

\bibliographystyle{IEEEtran}
\bibliography{citation_ieee}

@misc{starlink2025progress,
  title        = {{Starlink 2025 Progress Report}},
  year         = {2025},
  howpublished = {[Online]. Available: \url{https://starlink.com/progress}}
}

@misc{fcc2026nextgen,
  title        = {{FCC Approves Next-Gen Satellite Constellation}},
  howpublished = {[Online]. Available: \url{https://www.fcc.gov/document/fcc-approves-next-gen-satellite-constellation}}
}

@misc{oneweb,
  title        = {{OneWeb LEO Constellation}},
  howpublished = {[Online]. Available: \url{https://www.eutelsat.com/satellite-network/oneweb-leo-constellation}}
}

@misc{qianfan,
  title        = {{China's New Mega-Constellation Marks Milestone in Satellite Internet}},
  howpublished = {[Online]. Available: \url{https://english.www.gov.cn/news/202408/09/content_WS66b55ad9c6d0868f4e8e9cf8.html}}
}

@misc{kuiper,
  title        = {{Amazon LEO}},
  howpublished = {[Online]. Available: \url{https://www.aboutamazon.com/what-we-do/devices-services/amazon-leo}}
}

@inproceedings{sate,
  author    = {Hao Wu and Yizhan Han and Mohit Rajpal and Qizhen Zhang and Jingxian Wang},
  title     = {{SaTE}: Low-Latency Traffic Engineering for Satellite Networks},
  booktitle = {Proc. ACM SIGCOMM},
  pages     = {896--916},
  year      = {2025}
}

@inproceedings{megareduce,
  author    = {Zeqi Lai and Yibo Wang and Hewu Li and Qian Wu and Qi Zhang and Yunan Hou and Jun Liu and Yuanjie Li},
  title     = {Your Mega-Constellations Can Be Slim: A Cost-Effective Approach for Constructing Survivable and Performant {LEO} Satellite Networks},
  booktitle = {Proc. IEEE INFOCOM},
  pages     = {521--530},
  year      = {2024}
}

@inproceedings{tinyleo,
  author    = {Yuanjie Li and Yimei Chen and Jiabo Yang and Jinyao Zhang and Bowen Sun and Lixin Liu and Hewu Li and Jianping Wu and Zeqi Lai and Qian Wu and Jun Liu},
  title     = {Small-Scale {LEO} Satellite Networking for Global-Scale Demands},
  booktitle = {Proc. ACM SIGCOMM},
  pages     = {917--931},
  year      = {2025}
}

@article{howmanyleo,
  author  = {Ruoqi Deng and Boya Di and Hongliang Zhang and Linling Kuang and Lingyang Song},
  title   = {Ultra-Dense {LEO} Satellite Constellations: How Many {LEO} Satellites Do We Need?},
  journal = {IEEE Trans. Wireless Commun.},
  volume  = {20},
  number  = {8},
  pages   = {4843--4857},
  month   = aug,
  year    = {2021},
  doi     = {10.1109/TWC.2021.3062658}
}

@inproceedings{short,
  author    = {Yuanjie Li and Lixin Liu and Hewu Li and Wei Liu and Yimei Chen and Wei Zhao and Jianping Wu and Qian Wu and Jun Liu and Zeqi Lai},
  title     = {Stable Hierarchical Routing for Operational {LEO} Networks},
  booktitle = {Proc. ACM MobiCom},
  pages     = {296--311},
  year      = {2024}
}

@article{eunomia,
  author  = {Qi Zhang and Kun Qiu and Zhe Chen and Wenjun Zhu and Xiaofan Xu and Ping Du and Yue Gao},
  title   = {{Eunomia}: A Multicontroller Domain Partitioning Framework in Hierarchical Satellite Networks},
  journal = {IEEE J. Sel. Areas Commun.},
  volume  = {44},
  pages   = {2807--2820},
  year    = {2026},
  doi     = {10.1109/JSAC.2025.3645017}
}

@inproceedings{satflow,
  author    = {Sheng Cen and Qiying Pan and Yifei Zhu and Bo Li},
  title     = {{SatFlow}: Scalable Network Planning for {LEO} Mega-Constellations},
  booktitle = {Proc. IEEE ICNP},
  pages     = {1--11},
  year      = {2024}
}

@article{dynastn,
  author  = {Shuyang Li and Qiang Wu and Ran Wang},
  title   = {Dynamic Discrete Topology Design and Routing for Satellite--Terrestrial Integrated Networks},
  journal = {IEEE/ACM Trans. Netw.},
  volume  = {32},
  number  = {5},
  pages   = {3840--3853},
  year    = {2024}
}

@inproceedings{topology27000,
  author    = {Debopam Bhattacherjee and Ankit Singla},
  title     = {Network Topology Design at 27,000 km/hour},
  booktitle = {Proc. ACM CoNEXT},
  pages     = {341--354},
  year      = {2019},
  doi       = {10.1145/3359989.3365407}
}

@inproceedings{dotd,
  author    = {Dara Ron and Faisal Ahmed Yusufzai and Sebastian Kwakye and Satyaki Roy and Nishanth Sastry and Vijay K. Shah},
  title     = {Time-Dependent Network Topology Optimization for {LEO} Satellite Constellations},
  booktitle = {Proc. IEEE INFOCOM},
  pages     = {1--10},
  year      = {2025}
}

@misc{cloudflare_as14593,
  title        = {{Traffic Trends from AS14593}},
  howpublished = {[Online]. Available: \url{https://radar.cloudflare.com/traffic/as14593?dateRange=7d}},
  note         = {Accessed: Jun. 25, 2026}
}

@misc{gpwv4,
  title        = {{Gridded Population of the World, Version 4 (GPWv4): Population Density, Revision 11}},
  howpublished = {[Online]. Available: \url{https://www.earthdata.nasa.gov/data/catalog/sedac-ciesin-sedac-gpwv4-popdens-r11-4.11}},
  note         = {Accessed: Jun. 26, 2026}
}

@misc{celestrak,
  title        = {{CelesTrak}},
  year         = {2026},
  howpublished = {[Online]. Available: \url{https://celestrak.org}},
  note         = {Accessed: Jul. 5, 2026}
}

@inproceedings{selfdriving,
  author    = {Y. Li and H. Li and W. Liu and L. Liu and W. Zhao and
               Y. Chen and J. Wu and Q. Wu and J. Liu and Z. Lai and H. Qiu},
  title     = {A Networking Perspective on {Starlink}'s Self-Driving
               {LEO} Mega-Constellation},
  booktitle = {Proc. ACM MobiCom},
  year      = {2023},
  pages     = {1--16},
  doi       = {10.1145/3570361.3592519}
}

@inproceedings{geocheckpoint,
  author    = {Valentin Hartig and Marcin Bosk and Nitinder Mohan and Paulo Mendes},
  title     = {Segment Routing Based on Geographic Checkpoints},
  booktitle = {Proc. ACM LEO-NET},
  pages     = {25--30},
  year      = {2024}
}

@inproceedings{topologyparameters,
  author    = {Wenyi Zhang and Zihan Xu and Sangeetha Abdu Jyothi},
  title     = {An In-Depth Investigation of {LEO} Satellite Topology Design Parameters},
  booktitle = {Proc. ACM LEO-NET},
  pages     = {1--6},
  year      = {2024}
}

@article{zhang2022scalable,
  author  = {Shengyu Zhang and Kwan L. Yeung},
  title   = {Scalable Routing in Low-Earth Orbit Satellite
             Constellations: Architecture and Algorithms},
  journal = {Comput. Commun.},
  volume  = {188},
  pages   = {26--38},
  year    = {2022},
  doi     = {10.1016/j.comcom.2022.02.015}
}

\end{document}